\documentclass[aps,pre,reprint,showkeys,superscriptaddress]{revtex4-2}

\usepackage{amsmath,amssymb}
\usepackage{graphicx}
\usepackage{booktabs}
\usepackage{xcolor}
\usepackage{hyperref}

\newcommand{\Tcoh}{T^{*}}
\newcommand{\meff}{m^{*}/m_{0}}
\newcommand{\TVD}{D_{\mathrm{TV}}}

\begin{document}

\title{First-digit statistics reveal data-curation fingerprints in a heavy-fermion database}

\author{Hiroki Wadati}
\email{wadati@sci.u-hyogo.ac.jp}
\affiliation{Department of Material Science, Graduate School of Science, University of Hyogo, Ako, Hyogo 678-1297, Japan}
\affiliation{Institute of Laser Engineering, The University of Osaka, Suita, Osaka 565-0871, Japan}
\author{S. V. Dordevic}
\affiliation{The University of Akron, Akron, 44325, OH, USA}
\date{\today}

\begin{abstract}
Benford's law is often treated as a property of a numerical
data set, but materials databases mix directly reported
measurements with graph-extracted, model-converted, and
rounded values. We compare the first-digit statistics of
the coherence temperature $T^*$, Sommerfeld coefficient
$\gamma$, and mass enhancement $m^*/m_0$ for the same
217 heavy-fermion compounds. The distribution of $\gamma$
is consistent with Benford's law, whereas $T^*$ deviates
strongly and $m^*/m_0$ shows intermediate behavior.
These differences follow the construction of the database:
212 of 217 $T^*$ values lie on a 5-K grid, while the mass
column combines literature values with estimates derived
from $\gamma$ and rounded to integers. A controlled Monte
Carlo experiment shows that five-unit quantization produces
a substantially larger first-digit perturbation than integer
rounding over comparable logarithmic ranges. The observed
ordering therefore does not imply three distinct physical
laws, but instead reflects how measurements are extracted,
converted, and tabulated. First-digit statistics can thus
serve as a diagnostic of database provenance when physical
range and reporting resolution are analyzed together.
\end{abstract}

\maketitle

\section{Introduction}

For a positive number whose first nonzero digit is $d\in\{1,\ldots,9\}$, Benford's law assigns the probability
\begin{equation}
P_{\mathrm B}(d)=\log_{10}\!\left(1+\frac{1}{d}\right).
\label{eq:benford}
\end{equation}
The distribution has been observed in heterogeneous data spanning many scales \cite{Benford1938,Hill1995,Sambridge2010}. It is scale invariant: multiplication of every value by a nonzero constant does not change an exactly Benford distribution. Conversely, agreement is not expected for every physical quantity. Restricted ranges, preferred energy scales, selection rules, finite resolution, and rounding can all generate systematic departures.

Recent applications to condensed-matter data illustrate both sides of this issue. Superconducting critical temperatures can display the familiar excess of small leading digits \cite{Wadati2026AJP}, whereas Curie temperatures are constrained by physical scales and need not follow Eq.~\eqref{eq:benford} \cite{Wadati2026PhysicaA}. Those comparisons, however, involve different material populations. A stronger controlled question is whether several observables compiled for the \emph{same} compounds have the same first-digit statistics.

Heavy-fermion compounds provide a useful test. Their low-temperature state is commonly characterized by the coherence temperature $\Tcoh$, the Sommerfeld coefficient $\gamma$, and the quasiparticle mass enhancement $\meff$. These quantities are physically related, but they do not enter the literature in the same way. The coefficient $\gamma$ is routinely reported from low-temperature specific heat. The crossover scale $\Tcoh$ is often identified from a broad maximum in resistivity rather than a sharp transition \cite{Yang2008,Dordevic2024}. Effective mass is more method dependent: specific heat, photoemission, optical spectroscopy, quantum oscillations, and critical-field measurements probe different masses and can give substantially different values \cite{Joynt2002,Dordevic2024}.

Here we analyze a database assembled for machine-learning studies of heavy fermions \cite{Dordevic2024}. The same 217 rows contain all three observables, eliminating sample-size and material-selection differences. We show that their apparent ordering of Benford conformity is closely aligned with the database-construction procedure: directly tabulated $\gamma$, graph-extracted and coarsely quantized $\Tcoh$, and model-dependent, rounded $\meff$. The aim is not to use Benford conformity as a quality score. Rather, we ask what first-digit statistics can reveal about how physical measurements are transformed into database entries.

\section{Database construction and statistical methods}

\subsection{Heavy-fermion observables}
The workbook contains 225 rows, of which eight are separators between material groups. The remaining 217 rows each provide a positive value of $\Tcoh$, $\gamma$, and $\meff$. The version analyzed here contains 11 compounds added after the publication of Ref.~\cite{Dordevic2024} and therefore includes 217 physical entries, compared with 206 in the original database. We retain all 217 compounds for each comparison and apply no value-dependent exclusions or imputation.

The original database was compiled from books, reviews, research papers, and online sources \cite{Dordevic2024}. For most entries, $\Tcoh$ was obtained from the maximum of the resistivity curve. Because digitized numerical data were generally unavailable and the crossover maximum is broad, the curve was commonly read in steps of approximately 5~K. Values of $\gamma$ were taken from the electronic specific-heat coefficient and are widely reported for heavy fermions.

The entries for $\meff$ require special care. When a literature value was available, the database preferentially used the thermal effective mass inferred from specific heat, although other experimental definitions also occur. Otherwise, $\meff$ was estimated from $\gamma$ using the approximate free-electron relation between the Sommerfeld coefficient and carrier mass \cite{Kittel2018}. For a three-dimensional parabolic band,
\begin{equation}
 \gamma_V=\frac{\pi^2 k_{\mathrm B}^2}{3}D(E_{\mathrm F})
 =\frac{k_{\mathrm B}^2 m^* k_{\mathrm F}}{3\hbar^2},
 \label{eq:gamma_mass}
\end{equation}
where $\gamma_V$ is the Sommerfeld coefficient per unit volume, $D(E_{\mathrm F})$ is the density of states per unit volume including spin, and $k_{\mathrm F}$ is the Fermi wave vector. Equation~\eqref{eq:gamma_mass} gives $\gamma\propto m^*$ only when the carrier density and associated conversion from volume to molar units are assumed to be comparable. It is therefore a rough estimate for multiband, strongly correlated heavy-fermion materials, not a universal conversion between $\gamma$ and $m^*$.

For the database compilation, numerical conversion factors corresponding approximately to $\gamma/(m^*/m_0)=3$--5 in the workbook units were used, and the resulting masses were normally rounded to the nearest integer. Row-level labels distinguishing literature values from converted values were not retained; consequently, we analyze the compiled column as a whole and do not assign a provenance class to individual mass entries.

\subsection{First-digit statistics}

For each positive value $x$, we extract its first nonzero decimal digit. If $p_d$ is the observed fraction for digit $d$, departure from Eq.~\eqref{eq:benford} is summarized by the total variation distance
\begin{equation}
\TVD=\frac{1}{2}\sum_{d=1}^{9}\left|p_d-P_{\mathrm B}(d)\right|.
\end{equation}
We also report the mean absolute deviation, Pearson's $\chi^2$ test with eight degrees of freedom, and a Kolmogorov--Smirnov test of uniformity for the fractional part of $\log_{10}x$. A Monte Carlo $p$ value is obtained from 200,000 multinomial samples of size 217 drawn from the exact probabilities in Eq.~\eqref{eq:benford}.

\subsection{Monte Carlo resolution-sensitivity experiment}

We use a controlled Monte Carlo experiment to isolate the effect of two reporting resolutions. For each replicate, we generate latent values as
\begin{equation}
 U_i\sim\mathcal{U}\!\left(\log_{10}x_{\min},\log_{10}x_{\max}\right),
 \qquad X_i=10^{U_i},
 \label{eq:latent_sample}
\end{equation}
where $x_{\max}/x_{\min}=10^3$. The fractional parts of $\log_{10}X_i$ are therefore uniform, so the parent distribution obeys Benford's law exactly \cite{BergerHill2021}. Each replicate contains 217 values, matching the database. We then apply the quantization operator
\begin{equation}
 Q_{\delta}(X_i)=\delta\,
 \operatorname{round}\!\left(\frac{X_i}{\delta}\right).
 \label{eq:quantization}
\end{equation}
For the $\Tcoh$-like condition, $(x_{\min},x_{\max},\delta)=(5,5000,5)$, representing values read on a five-kelvin grid. For the $\meff$-like condition, $(x_{\min},x_{\max},\delta)=(3,3000,1)$, representing integer tabulation. For each of 50,000 independent replicates in each condition, we calculate $\TVD$ both before and after quantization and record the paired change
\begin{equation}
 \Delta\TVD=\TVD[Q_{\delta}(X)]-\TVD[X].
 \label{eq:delta_tvd}
\end{equation}
Monte Carlo sampling is commonly used to characterize finite-sample Benford statistics \cite{Cerasa2022}; here it is adapted as a resolution-sensitivity test. The experiment is not intended to reconstruct the unavailable underlying measurements or their uncertainties. It asks the narrower counterfactual question: how strongly would the two documented reporting operations perturb the first-digit distribution of an otherwise Benford population with the same sample size and logarithmic span?

\section{Results}

\subsection{Observable-dependent first-digit distributions}

\begin{figure*}[t]
\centering
\includegraphics[width=0.94\textwidth]{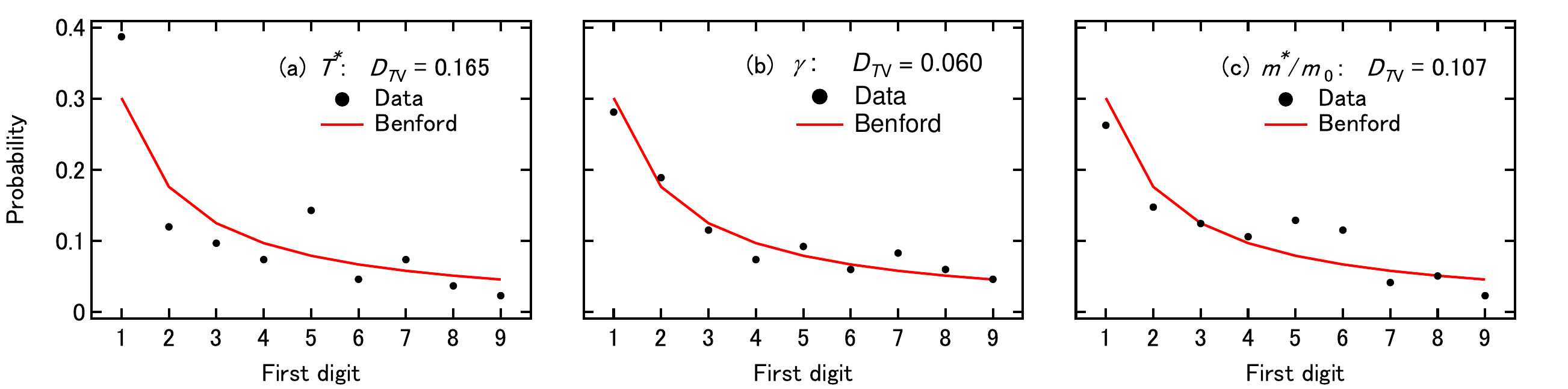}
\caption{First-digit distributions of (a) the coherence temperature $\Tcoh$, (b) Sommerfeld coefficient $\gamma$, and (c) mass enhancement $\meff$ for the same 217 heavy-fermion compounds. Solid red curves show Eq.~(1), and black circles represent the observed first-digit frequencies.
}
\label{fig:firstdigits}
\end{figure*}

Figure~\ref{fig:firstdigits} compares the three observables. The distribution of $\gamma$ follows the Benford curve closely, with $\TVD=0.060$ and $p_{\chi^2}=0.743$. In contrast, $\Tcoh$ has an excess of leading digits 1 and 5 and gives $\TVD=0.165$ and $p_{\chi^2}=3.75\times10^{-4}$. The mass enhancement is intermediate, with $\TVD=0.107$ and $p_{\chi^2}=0.010$. Monte Carlo tests based directly on TVD give the same ordering (Table~\ref{tab:stats}). Uniformity of the logarithmic mantissa is rejected for $\Tcoh$, retained for $\gamma$, and marginal for $\meff$.

\begin{table}[b]
\caption{Numerical coverage and Benford statistics. The Monte Carlo column gives the probability of a TVD at least as large as observed under an exact Benford null distribution.}
\label{tab:stats}
\begin{ruledtabular}
\begin{tabular}{lcccc}
Quantity & Decades & Unique & TVD & $p_{\rm MC}$ \\
\hline
$\Tcoh$ & 2.757 & 32  & 0.165 & $4.0\times10^{-5}$ \\
$\gamma$ & 3.204 & 110 & 0.060 & 0.706 \\
$\meff$  & 2.845 & 75  & 0.107 & 0.048 \\
\end{tabular}
\end{ruledtabular}
\end{table}

\subsection{Fingerprints of extraction and conversion}

\begin{figure*}[t]
\centering
\includegraphics[width=0.94\textwidth]{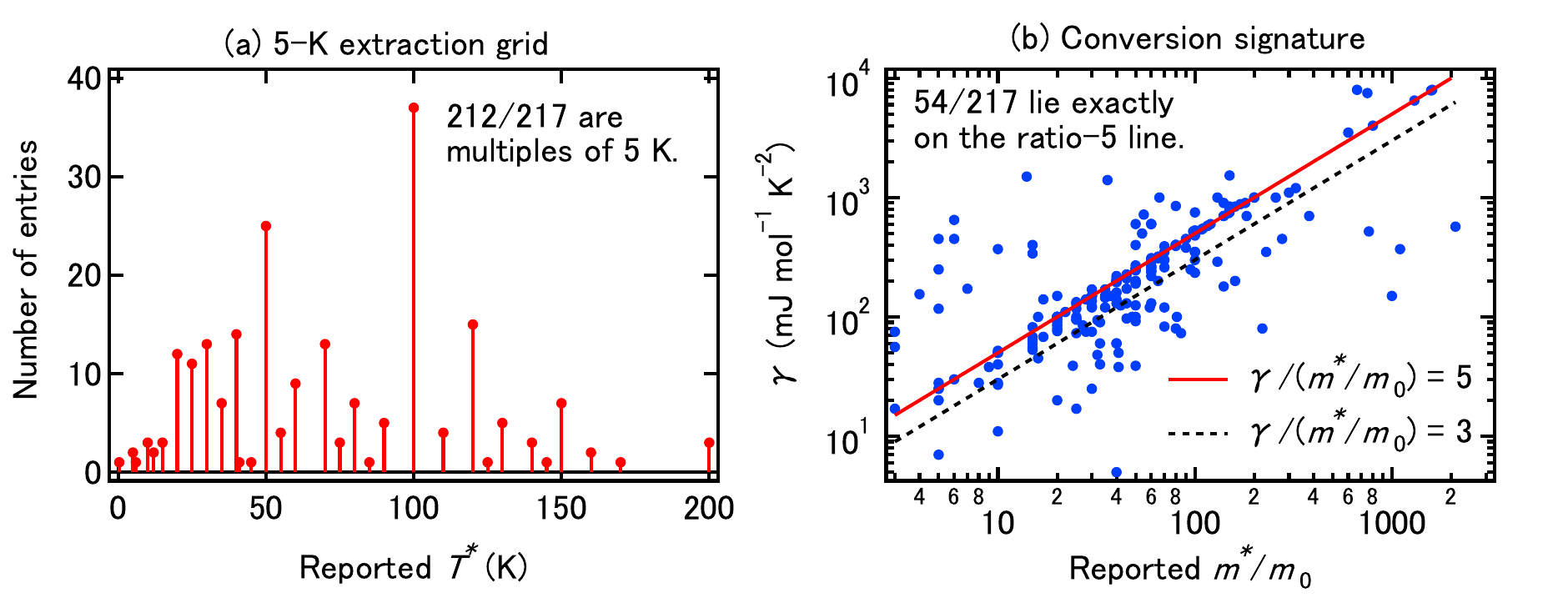}
\caption{Database-processing fingerprints. (a) Frequency of the reported $\Tcoh$ values. The near-universal five-kelvin grid follows from reading broad maxima from published resistivity curves. (b) Relation between $\gamma$ and $\meff$. The reference lines indicate numerical ratios of 3 and 5 in the workbook units; 54 entries lie exactly on the latter.}
\label{fig:fingerprints}
\end{figure*}

The $\Tcoh$ column carries an unusually clear resolution signature. It contains only 32 distinct values; 212 of 217 entries (97.7\%) are multiples of 5~K, and 178 (82.0\%) are multiples of 10~K. The largest accumulations occur at 50 and 100~K [Fig.~\ref{fig:fingerprints}(a)]. This structure quantitatively corroborates the database-construction protocol: $\Tcoh$ was generally read from resistivity maxima at approximately five-kelvin resolution. It also explains the prominent leading digits 1 and 5 without invoking a new heavy-fermion scaling law.

The $\gamma$ and $\meff$ columns show a different signature. Their logarithms are correlated ($r=0.715$), and 
the median numerical ratio $\gamma/(m^*/m_0)$ is 4.9. 
A total of 115 entries lie between ratios 3 and 5, while 54 lie exactly on the ratio 5 [Fig.~\ref{fig:fingerprints}(b)]. The exact pileup is consistent with an approximate conversion followed by integer rounding. However, the broad scatter and extreme ratios also reflect the coexistence of literature masses and several experimental definitions. Because the row-level source of each mass was not recorded, these contributions cannot be separated retrospectively.

\subsection{Resolution sensitivity}
Figure 3(a) summarizes the observed ordering of
$D_{\mathrm{TV}}$ among the three database observables, whereas Fig.~3(b) shows the resolution-sensitivity experiment. Quantization to the nearest five units gives $\Delta D_{\mathrm{TV}}>0$ in 88.5\% of replicates, with a median $\Delta D_{\mathrm{TV}}$ of 0.028. Quantization to the nearest integer gives $\Delta D_{\mathrm{TV}}>0$ in only 60.2\% of replicates, with a median $\Delta D_{\mathrm{TV}}$ of 0.004.


This distinction matters for interpreting the real database. The simulation supports coarse extraction as a substantial contributor to the $\Tcoh$ deviation. It does \emph{not} explain the mass result by integer rounding alone. The intermediate behavior of $\meff$ more plausibly reflects a combination of reduced numerical diversity, approximate conversion, heterogeneous experimental definitions, and rounding.

\begin{figure*}[t]
\centering
\includegraphics[width=0.88\textwidth]{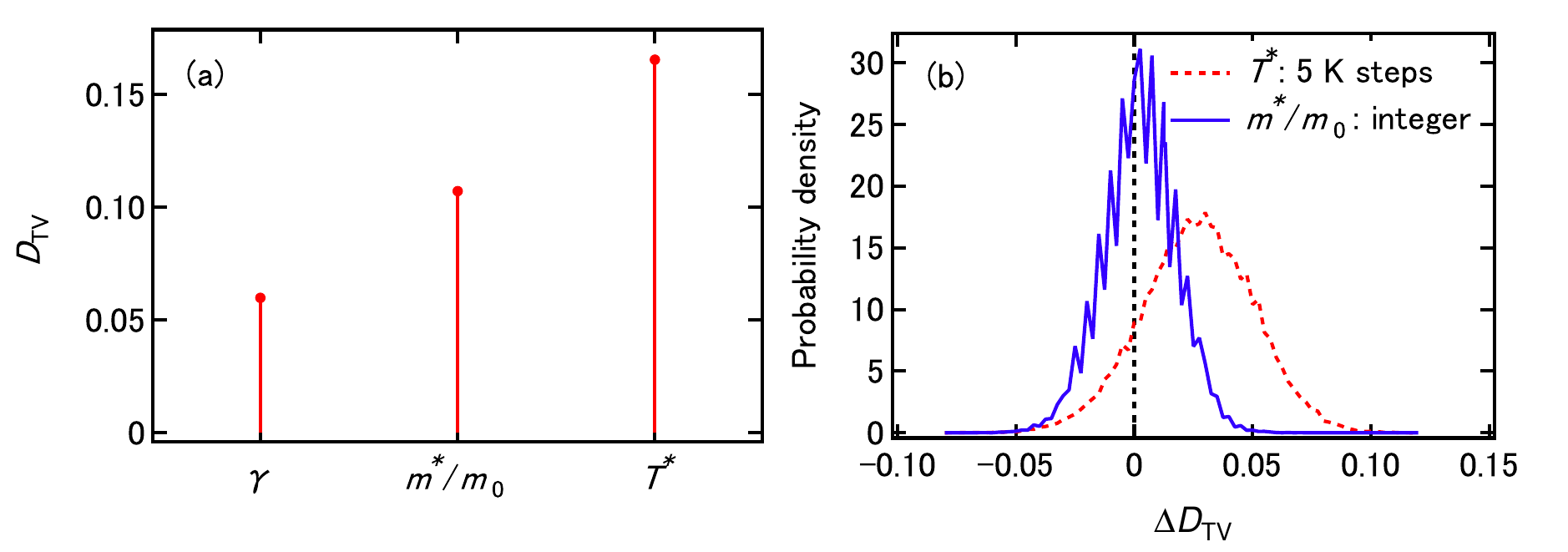}
\caption{Observed deviations and simulated quantization effects. (a) Observed total variation distances $D_{\mathrm{TV}}$ for $\gamma$, $m^*/m_0$, and $T^*$. (b) Probability-density distributions of the paired change $\Delta D_{\mathrm{TV}} = D_{\mathrm{TV}}[Q_\delta(X)]-D_{\mathrm{TV}}[X]$ obtained from 50,000 Monte Carlo samples of size $N=217$. The red dotted curve represents quantization to the nearest 5 K, modeling the reporting resolution of $T^*$, and the blue solid curve represents rounding to the nearest integer, modeling the reporting of $m^*/m_0$. The vertical dashed line marks $\Delta D_{\mathrm{TV}}=0$. Five-kelvin quantization produces a substantially larger increase in $D_{\mathrm{TV}}$ than integer rounding.}
\label{fig:resolution}
\end{figure*}

\section{Discussion}

The same compounds and the same sample size underlie all three distributions, so the contrast cannot be attributed to unmatched material populations. Instead, the ordering of Benford conformity follows a hierarchy of numerical mediation. The most directly reported observable, $\gamma$, is compatible with Benford's law. The graph-extracted and coarsely quantized crossover scale, $\Tcoh$, deviates strongly. The model-dependent and rounded mass column lies between them.

This result changes the physical interpretation of a Benford test. Conformity does not validate each entry, and deviation does not identify erroneous data. A first-digit distribution reflects the combined action of the underlying physical population, accessible range, experimental resolution, extraction procedure, model conversion, rounding, and database selection. In the present case, the prominent structure in $\Tcoh$ is an honest record of limited graphical resolution for a broad crossover. Similarly, the structure in $\meff$ records that ``effective mass'' is not a unique experimental observable and that some values were estimated from $\gamma$.

The scale invariance of Benford's law provides an additional constraint. If $\gamma$ were exactly Benford distributed and every mass were obtained by multiplication by one fixed constant, the derived mass would also be Benford distributed. Therefore a simple conversion alone cannot account for the observed difference. Variation of the conversion factor, mixing of converted and literature values, method-dependent masses, and final rounding are essential parts of the interpretation.

The strongest limitation is the absence of row-level provenance for $\meff$. We cannot compare converted and independently reported masses or stratify literature values by experimental technique. A future database should store the source reference, experimental definition, extraction rule, conversion formula, uncertainty, and rounding resolution for every value. Such metadata would permit a preregistered test of whether first-digit signatures can classify data provenance at the level of individual entries. The present analysis establishes the aggregate signature but not an entry-wise classifier.

\section{Conclusion}

Three related observables for the same 217 heavy-fermion compounds exhibit different first-digit statistics. The Sommerfeld coefficient is compatible with Benford's law, the coherence temperature deviates strongly, and the mass enhancement is intermediate. Information from the database-construction procedure resolves this pattern: $\Tcoh$ was commonly extracted from resistivity graphs in five-kelvin steps, while $\meff$ combines several definitions with approximate conversion from $\gamma$ and integer rounding. Direct fingerprints---212 coherence temperatures on a five-kelvin grid and 54 exact mass-conversion ratios---connect the statistics to those operations. Benford analysis is therefore most informative when treated not as a universal test of physical data, but as a scale-sensitive diagnostic of how measurements become database entries.

\begin{acknowledgments}
This work was supported by the JSPS KAKENHI under Grant No. JP25H01251.
\end{acknowledgments}

\section*{Data and code availability}
The analyzed workbook accompanies the source database study. The analysis script supplied with this manuscript reproduces all statistics and figures from the 217 complete physical entries.

\bibliography{references}

\end{document}